\documentclass[sigconf,nonacm]{acmart}

\usepackage{booktabs}
\usepackage{array}
\usepackage{amsmath}
\usepackage{algorithm}
\usepackage[noend]{algpseudocode}
\definecolor{lockedbg}{HTML}{EAF1FB}
\definecolor{refgray}{HTML}{5B6777}
\newcommand{\tabsetup}{%
  \centering\small
  \setlength{\heavyrulewidth}{0.95pt}%
  \setlength{\lightrulewidth}{0.55pt}%
  \setlength{\cmidrulewidth}{0.42pt}%
  \setlength{\aboverulesep}{2pt}%
  \setlength{\belowrulesep}{2.2pt}%
  \setlength{\tabcolsep}{2.2pt}%
  \setlength{\extrarowheight}{0.5pt}%
  \renewcommand{\arraystretch}{1.10}}
\newcommand{\benchmarkspacing}{\renewcommand{\arraystretch}{0.92}}
\newcommand{\thead}[1]{{\bfseries\boldmath #1}}
\newcommand{\best}[1]{{\bfseries\boldmath #1}}
\newcommand{\second}[1]{\underline{#1}}
\newcommand{\ci}[1]{\textcolor{refgray}{#1}}
\makeatletter

\newcommand{\rowband}{%
  \rlap{\color{lockedbg}\vrule width\linewidth height\ht\@arstrutbox depth\dp\@arstrutbox}%
}
\newcommand{\newdomain}{\rowband\bfseries}
\makeatother

\newcommand{\on}{\textsc{on}}
\newcommand{\off}{\textsc{off}}

\setcopyright{none}
\begin{document}
\title[After Cold Start: Why Post-Cutoff Items Still Miss the Candidate List]{After Cold Start: Why Post-Cutoff Items\texorpdfstring{\\}{ }Still Miss the Candidate List}
\author{Xiang Chen}
\authornote{Both authors contributed equally to this work and share first authorship.}
\affiliation{
  \institution{Tongji University}
  \city{Shanghai}
  \country{China}
}
\author{Kong Wang}
\authornotemark[2]
\affiliation{
  \institution{Hunan University}
  \city{Changsha}
  \country{China}
}

\begin{abstract}
We replay 575,488 daily recommendation requests across six domains to ask why items first seen after training still miss the candidate list. Of 148,869 target events with at least 20 prior interactions, 54.62\% miss the top 120 when we read 32 neighbors per anchor and enable two-hop retrieval. No stream proposes the item in 97.49\% of these misses. Most misses on Steam and MovieLens have a direct edge beyond rank 64. Most in four Amazon categories lack a direct edge from recent anchors. In a post hoc experiment, we vary which neighbors at ranks 33--64 can enter. Adding only post-cutoff neighbors raises user-averaged coverage of these well-supported targets by 0.393--4.127 percentage points across the six domains. Adding pre-cutoff neighbors as well costs 0.261--6.062 points relative to this policy. On Steam, selective expansion recovers 4,281 of the 4,330 earlier hits lost under full expansion. Its NDCG@10 point estimate for pre-cutoff items falls in every domain. In a separate fixed-slot test, personal paths beat matched donor paths in all six domains. Recent popularity still beats personal paths by 1.8921 points (95\% confidence interval [1.4813, 2.3071]) in the sole locally prespecified comparison on Industrial and Scientific.
\end{abstract}


\begin{teaserfigure}
\centering
\includegraphics[width=\textwidth]{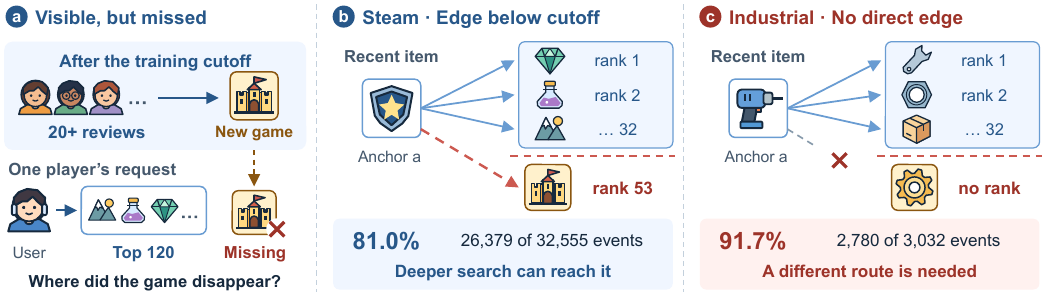}
\caption{Among targets with at least 20 prior interactions that no channel proposes, most have a direct edge beyond rank 32 on Steam. Most lack an edge from recent anchors on Industrial. The items and rank 53 are illustrative.}
\Description{Item c becomes visible after training. On Steam, 26,379 of 32,555 unproposed well-supported targets have an edge deeper than rank 32 from a recent anchor a. On Industrial, 2,780 of 3,032 have no such direct edge at any depth.}
\label{fig:motivation}
\end{teaserfigure}
\maketitle

\section{Introduction}

Two new games each have a hundred reviews. One ranks 53rd among transitions from a player's recent game. The other shares no transition with any of her recent games. Reading 32 direct neighbors misses both. Reading 64 can reach only the first (Figure~\ref{fig:motivation}).

\begin{figure*}[t]
\centering
\includegraphics[width=\textwidth]{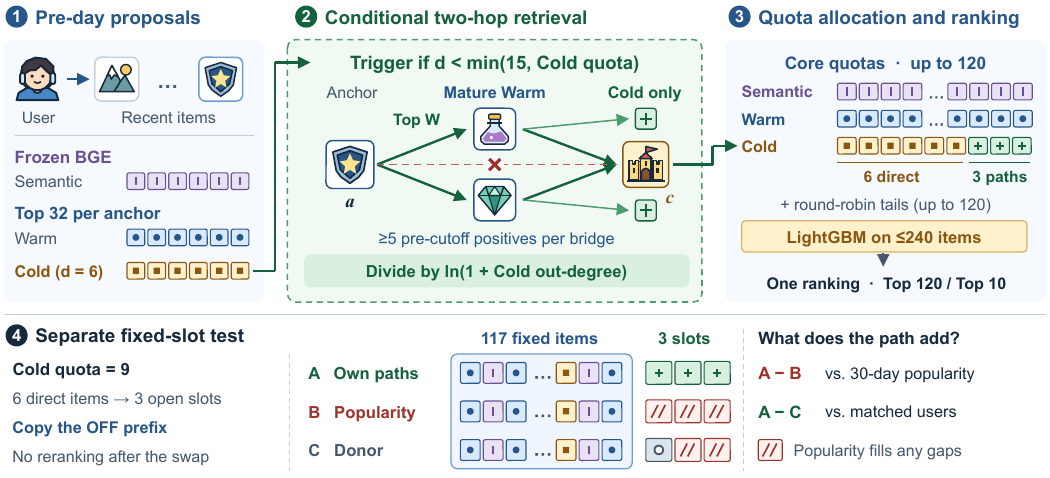}
\caption{CT-SSR and its fixed-slot test. Steps 1--3 illustrate six direct Cold proposals for a quota of nine. Two Warm neighbors lead to the same game. In the separate test below, all policies keep the first 117 items and fill the final three without reranking.}
\Description{The graph reaches the castle game via two established games when direct supply is short. The Cold stream appends three paths. A separate experiment changes the last three slots, drawing on personal paths, popularity or a donor followed by popularity.}
\label{fig:method}
\end{figure*}

Rankers depend on upstream proposals~\cite{covington2016youtube}. Cold-start studies often begin with zero feedback~\cite{schein2002coldstart,volkovs2017dropoutnet}. Even a union of retrievers can miss new items when post-training interactions are withheld~\cite{dong2026lhf}. As reviews arrive, popularity can rise without creating a route from this player's history.

Aggregate coverage hides which remedy could help. A new ranker can promote a game already in the scoring pool. Reaching a game outside that pool requires a change upstream. Even then, new candidates can push an old hit out of the list.

We call items first observed after the training cutoff \emph{Cold} and earlier items \emph{Warm}. We replay 575,488 requests with 766,657 target events across six domains using Cold-Targeted Stratified Streaming Retrieval (CT-SSR) as an experimental system (Figure~\ref{fig:method}). Three findings connect local access to competition for 120 slots.

\textbf{Local access (RQ1--2).} We locate the first failed stage and inspect the full graph. Most misses on Steam and MovieLens have a deep direct edge. Most in retail lack a direct edge from recent anchors at any depth.

\textbf{Competition (RQ3).} Reading deeper can admit more Cold targets for scoring while returning fewer of them. We separate Warm and Cold neighbors at ranks 33--64. Adding only Cold neighbors improves coverage for targets with at least 20 prior interactions in every domain. Adding Warm neighbors too erodes that gain. The selective policy also lowers Warm NDCG@10 by point estimate in all six domains.

\textbf{Path assignment (RQ4).} Mixture optimization~\cite{huang2025fusion} can change several channels at once. We fix the ranked prefix and vary only the last slots. Personal paths beat matched donor paths, yet recent popularity~\cite{ji2020revisit} has the highest coverage point estimates.

\section{Tracing a Target through Retrieval}
\label{sec:protocol}

\subsection{A catalog that changes every day}

Future feedback can create edges or change ranks~\cite{ji2023critical,sun2023fresh}. All requests on UTC day $t$ use the snapshot through $t-1$. We update histories, counts, the catalog and the graph only after scoring the day.

Let $p_j$ be the domain's $j$th event-time percentile aligned to a UTC day. Pre-$p_{80}$ positives define the Warm vocabulary. We admit users with at least two such records \emph{before} deduplicating by user, item and day. All users update the graph. We fit on $[p_{80},p_{85})$, tune on $[p_{85},p_{90})$ and test from $p_{90}$, without full-history $k$-core filtering. Repeats update history. Only first positives per user--item pair serve as targets. All targets of a request $(u,t)$ share a list.

An item becomes observable the day after its first positive. An \emph{eligible} Cold target is observable and absent from the user's history. First-day targets count as misses in Overall and all-Cold metrics. We retain the earlier split by positives before $t$ (1--19 or $20+$). Items can cross this threshold. First observation can lag launch, and we lack historical text snapshots.

\subsection{What counts as a miss?}

For each eligible target $e$, indicators of proposal $P_e$, admission to the scoring pool $U_e$ and return among $K=120$ distinct items $R_e$ satisfy $R_e\le U_e\le P_e$. Hence
\begin{equation}
  1-R_e=(1-P_e)+(P_e-U_e)+(U_e-R_e).
  \label{eq:stops}
\end{equation}
After checking availability and history, we assign each miss to its first failed stage and split hits at rank ten. Proposals include the first $K$ semantic and path candidates per stream and all direct candidates enumerated during allocation. A deeper semantic match counts as unproposed.

Let $\rho_e$ be the best outgoing rank of the target across recent anchors in that morning's graph. At depth $L$, $\rho_e\le L$ gives a direct route, $L<\rho_e<\infty$ indicates truncation, and $\rho_e=\infty$ means no edge from these anchors. We separately log legal paths and traversal. These labels may overlap, unlike the failures in Eq.~\eqref{eq:stops}.

\paragraph{Event counts and user averages.}
Traces count events. Policy comparisons average over users $U_G$ with events $E_{uG}$ in group $G$. For gain $h$ and rank $r_e$ (infinite for a miss),
\begin{equation}
  M_G(h)=\frac{100}{|U_G|}\sum_{u\in U_G}
       \frac{\sum_{e\in E_{uG}}h(r_e)}{|E_{uG}|}.
  \label{eq:macro}
\end{equation}
Coverage ($\cov@K$) uses $\mathbf{1}[r\le K]$. Per-target NDCG@10 uses $1/\log_2(1+r)$ through rank ten and zero thereafter, with ideal gain one per target even on multi-positive days. We compute Overall directly since user groups overlap. For equal item weights we replace users in Eq.~\eqref{eq:macro} with distinct target items and average each item's events first. Differences use percentage points (pp).

\section{CT-SSR as an Experimental System}
\label{sec:method}

We vary graph traversal before ranking or replace Cold slots after ranking. Both tests use the same trigger.

\begin{table*}[t]
\caption{Test cohorts and retrieval settings. Eligible and $20+$ count Cold target events. The user count is for eligible Cold targets. Quotas follow semantic/Warm/Cold order. Shading marks Industrial.}
\label{tab:domains}
\tabsetup\benchmarkspacing
\begin{tabular*}{\linewidth}{@{\extracolsep{\fill}}lccccccccc@{}}
\toprule
\thead{Domain} & \thead{Test start} & \thead{Requests} & \thead{Targets} & \thead{Cold} & \thead{Eligible} & \thead{$20+$} & \thead{Users} & \thead{Quotas} & \thead{$W$} \\
\midrule
Steam & 2017-10-18 & 286,182 & 329,968 & 88,204 & 83,743 & 78,081 & 63,266 & 7/60/53 & 3 \\
ML20M & 2012-04-30 & 42,338 & 115,746 & 52,228 & 49,987 & 40,931 & 2,623 & 15/58/47 & 5 \\
Video Games & 2022-03-11 & 26,865 & 32,216 & 18,799 & 16,979 & 8,193 & 10,959 & 13/46/61 & 5 \\
Arts & 2022-08-26 & 99,360 & 135,388 & 58,962 & 44,218 & 9,362 & 23,757 & 62/49/9 & 5 \\
CDs \& Vinyl & 2020-03-18 & 77,546 & 100,508 & 50,175 & 32,476 & 8,511 & 16,821 & 12/43/65 & 5 \\
\newdomain Industrial & 2022-09-03 & 43,197 & 52,831 & 21,643 & 16,606 & 3,791 & 8,438 & 30/45/45 & 5 \\
 
\bottomrule
\end{tabular*}
\end{table*}

\subsection{Three streams and a second hop}

\paragraph{Semantic and direct candidates.}
Frozen BGE-small-en-v1.5~\cite{xiao2024cpack} encodes titles alone on Steam, with genres on ML20M and with categories on Amazon (128 tokens maximum). We average up to 50 normalized 384-dimensional CLS vectors from the last active day, renormalize and rank unseen observable items by exact cosine similarity. The original field separators were not archived.

\paragraph{Daily graph.}
At day's end we pair each user's deduplicated basket with their past ten active baskets. For every item $x$ in the $r$th most recent basket and $y$ in today's, add $1/\sqrt r$ to edge mass $C_{t+1}(x,y)$, counting adjacent baskets separately. Cross-day repeats count. We add no within-day edges. For $N_t$ visible items let $s_t(x,y)=\ln(1+N_t C_t(x,y)/15{,}000)$ at the start of day $t$.

From each of the last three active baskets take the three smallest IDs or all if fewer. Normalize basket weights $0.6^h$ ($h=0$ for the latest) and split each evenly among its anchor occurrences $x$, giving $\alpha_x$. For each $x$ take the top 32 vectorized neighbors by edge mass before history filtering, breaking ties by smaller ID. Sum $\alpha_x s_t(x,y)$ over contributing occurrences and split unseen items into Warm and Cold streams. The ranker uses up to 50 recent positives.

\paragraph{A route through an established item.}
Let $d$ count direct Cold items outside the semantic head and $k_C$ be their quota. If $d<\min(15,k_C)$, each anchor selects up to $W$ other Warm items from its top 32 in rank order, requiring five or more pre-$p_{80}$ positives. For bridge $b$, sum $\alpha_x(1-e^{-s_t(x,b)})$ over selecting occurrences to obtain $\pi_u(b)$. Count all its vectorized Cold neighbors $D_t^C(b)$ before truncation or filtering. Expand each nonempty bridge once. For bridges $B_u(c)$ with $c$ in their top 32 Cold neighbors,
\begin{equation}
   s_2(u,c)=\sum_{b\in B_u(c)}
   \frac{\pi_u(b)\,s_t(b,c)}{\ln(1+D_t^C(b))}.
   \label{eq:path}
\end{equation}
This downweights hubs~\cite{paudel2017rp3beta}. Append new unseen endpoints in descending score order, breaking ties by ID.

On Industrial ($k_C=45$), increasing $d$ from 14 to 15 stops traversal despite 30 open slots. A legal path can thus go unused.

\paragraph{From proposals to a scored pool.}
Semantic, Warm and Cold streams fill quotas $(k_S,k_W,k_C)$ totaling $K$. Unused direct candidates and the semantic tail fill vacancies in the core of up to $K$ distinct items. Cycling through each stream's remaining top-$K$ items adds up to $K$ more. We never insert missing targets.

\subsection{Varying traversal, depth and neighbor type}
\label{sec:interventions}

We cross traversal (\on{}, \off{}) with direct depth $L\in\{32,64\}$ in six domains. We fix rankers, quotas, bridges and the depth-32 trigger, then deduplicate against each depth's direct items. Industrial's depth-64 runs are post hoc.

Let $R_{L,j}(e)$ indicate return of a $20+$ Cold target at depth $L$ under policy $j$. We inspect
\begin{equation}
  \mathcal{D}=\{e:R_{32,\off}(e)=0,\, R_{32,\on}(e)=1,\, R_{64,\off}(e)=0\}.
  \label{eq:distinct}
\end{equation}
This set isolates recoveries missed by deeper direct search. It excludes shared hits and losses. We measure net utility separately by paired coverage differences.

\paragraph{Which neighbors enter?}
With traversal enabled, we keep the first 32 neighbors of each anchor. At original ranks 33--64, before history filtering, we admit neither type (00), Warm only (10), Cold only (01) or both (11). Other anchors and streams can still propose the same item. We keep the depth-32 trigger, bridges, quotas and ranker fixed. Each policy rebuilds the core and scoring pool, recomputes features and normalization, scores up to 240 candidates and returns up to 120. We measure the gain from adding Cold neighbors ($\Delta_C=01-00$) and the change from then adding Warm neighbors ($\Delta_W=11-01$).

\begin{table*}[t]
\caption{Overall per-target NDCG@10 (\%) in five retrospective domains. The first three models can retrieve only Warm IDs. Pop and Path share the original ranker. Bold and underline mark the two highest estimates. Table~\ref{tab:ranking} also compares separate fits.}
\label{tab:benchmarks}
\tabsetup\benchmarkspacing
\begin{tabular*}{\linewidth}{@{\extracolsep{\fill}}llccccc@{}}
\toprule
\thead{Method} & \thead{Adaptation in this study} & \thead{Steam} & \thead{ML20M} & \thead{Video Games} & \thead{Arts} & \thead{CDs \& Vinyl} \\
\midrule
SASRec~\cite{kang2018sasrec} & Warm IDs, self-attention & 3.465 & 1.516 & 0.671 & 0.436 & 0.173 \\
RIDRec~\cite{xia2026ridrec} & Warm IDs, three encoders & 3.438 & 1.552 & 0.725 & 0.586 & 0.189 \\
IDEA-SASRec~\cite{liao2025idea} & Warm IDs, invariant learning & 3.431 & 1.518 & 0.715 & 0.428 & 0.181 \\
\midrule UniSRec~\cite{hou2022unisrec} & Text adapter & 3.063 & 1.536 & 0.519 & 0.215 & 0.041 \\
CGRC~\cite{kim2024cgrc} & Graph reconstruction & 2.713 & 0.981 & 0.298 & 0.133 & 0.043 \\
PAM~\cite{luo2025pam} & Streaming updates & 1.297 & 0.753 & 0.003 & 0.017 & 0.012 \\
Let It Go~\cite{pembek2025letitgo} & Content initialization & 2.924 & 1.500 & 0.645 & 0.466 & 0.157 \\
\midrule LHF~\cite{dong2026lhf} & Learned selection on the CT-SSR pool & \second{6.154} & 5.413 & 2.239 & \second{0.723} & 1.641 \\
\midrule CT-SSR (Pop) & 30-day popularity in place of paths & 5.664 & \best{5.758} & \best{2.532} & 0.593 & \best{2.179} \\
CT-SSR (Path) & Conditional two-hop retrieval & \best{6.199} & \second{5.454} & \second{2.251} & \best{0.726} & \second{1.661} \\
 
\bottomrule
\end{tabular*}
\end{table*}

\subsection{Who should fill the same slots?}
\label{sec:slots}

In a separate test we reserve
\begin{equation}
 q=(k_C-d)\,\mathbf{1}\{d<\min(15,k_C)\}
\end{equation}
Cold slots and freeze the first $K-q$ items of the \off{} ranking. All sources exclude the prefix and recipient history. We never rerank.

\paragraph{A. Personal paths.}
We use the recipient's endpoints in Eq.~\eqref{eq:path} order, then fill any shortfall with B.

\paragraph{B. Recent popularity.}
We sort visible Cold items by positive count over the last 30 complete days (including zero), then cumulative count, both descending, then increasing ID.

\paragraph{C. Matched donor paths.}
We draw another admitted, triggered user from that morning's snapshot, whether active that day or not. C0 matches history length (2--4, 5--19, $20+$) and $q$ (1--5, 6--15, $16+$). Outside Arts, all triggers fall in the last $q$ bin. C1 instead matches history bin and exact $d$. C2 also matches days since last activity (1, 2--7, 8--30, 31--90, $91+$). We refilter for the recipient and average hits over five draws with replacement (seeds 101--105) before Eq.~\eqref{eq:macro}.

By default B fills each list's shortfall. For equal counts, truncate both path lists to the shorter length per draw, then backfill separately. Under C2 call these lists $A_{\rm eq}$ and $C_{\rm eq}$. Both use B if unmatched. We keep nontriggers and prefix hits. On triggers matched under all rules, we also cap all four lists at their common minimum and use identical fillers from B outside the union of retained endpoints.

\paragraph{What the fixed prefix guarantees.}
Let $T_{ej}$ be policy $j$'s tail for target $i_e$. Because both tails exclude the same prefix, prefix hits cancel. Each event contributes
\begin{equation}
 \Delta_e=\mathbf{1}[i_e\in T_{eA}\setminus T_{eB}]
          -\mathbf{1}[i_e\in T_{eB}\setminus T_{eA}]
 \label{eq:exclusive}
\end{equation}
to A$-$B. Only exclusive hits matter. Since $q\le k_C\le65$ (Table~\ref{tab:domains}), at least 55 ranks stay fixed. NDCG@10 cannot change. Studying the top ten requires allowing the ranker to reorder the candidates.

\subsection{Letting the ranker adapt}

The core model uses 11 features covering semantic and graph scores, graph presence, transition count, Cold status, log frequency and age, semantic and direct ranks, channel agreement, and history length. The joint model adds log path score, log path votes, inverse square root of best path rank, and core membership.

We standardize each model's scores on the request's core, replacing population standard deviations $\le 10^{-8}$ by one. For standardized scores $z_0,z_1$ and extension set $X$, we sort by
\begin{equation}
  S(i)=(1-w)z_0(i)+wz_1(i)-m\,\mathbf{1}[i\in X],
  \label{eq:score}
\end{equation}
breaking ties by smaller item ID.

Replacing paths upstream with B preserves available graph features. Each ranker trains on its own candidates (Appendix~\ref{sec:appendix}), so the source can change training examples, normalization and Warm ranks.

\section{Experimental Design}
\label{sec:setup}

\paragraph{Six domains.}
Table~\ref{tab:domains} covers Steam, MovieLens-20M (ML20M)~\cite{harper2015movielens} and four Amazon Reviews 2023 categories~\cite{hou2024amazon2023}, including Arts, Crafts \& Sewing (Arts) and Industrial and Scientific (Industrial). We count every Steam review through 2018-01-05 without filtering on the recommendation flag, and ratings $\ge4$ elsewhere. Multi-target requests (74,210) contain 34.62\% of targets overall and 75.60\% on ML20M.

\paragraph{What was fixed before testing.}
Five domains informed development. After tests on Musical Instruments we chose Industrial, excluding eight shared parent ASINs. Before testing it, we recorded the protocol, tuned prefix model and sole primary contrast locally (natural A$-$B on user-averaged eligible Cold $\cov@120$, Table~\ref{tab:slots}). We had no external registration. All follow-up analyses, including selective expansion, depth-specific refitting and tighter donor matching, reuse the six test windows and are post hoc. The six domains share three data sources.

\begin{figure*}[t]
\centering
\includegraphics[trim=0 4bp 0 0,clip,width=\textwidth]{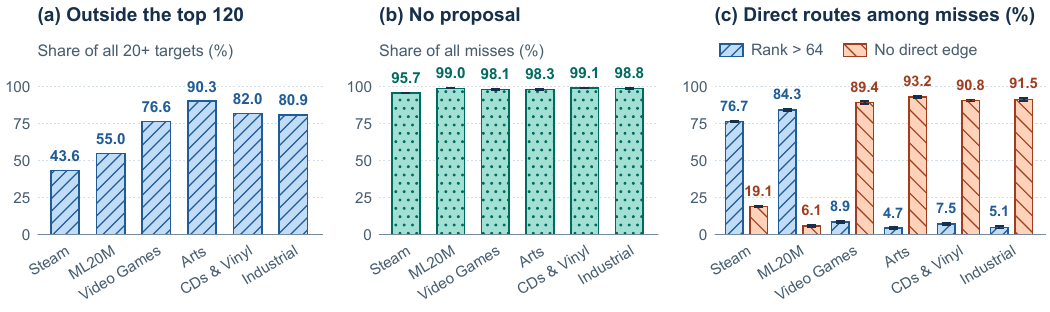}
\caption{32/\on{} for $20+$ Cold targets. (a) Miss rate. (b--c) Shares of all misses. The remainder in (c) has a direct edge within 64. Whiskers in (b--c) give 95\% user bootstrap intervals.}
\Description{Across six domains, 43.6 to 90.3 percent of targets miss the list. Over 95 percent of misses lack a proposal. The best direct edge ranks beyond 64 for 76.7 percent of Steam misses and 84.3 percent of MovieLens misses. Between 89.4 and 93.2 percent of Amazon misses lack any direct edge from the recent anchors.}
\label{fig:miss}
\end{figure*}

\begin{figure*}[t]
\centering
\includegraphics[trim=0 4bp 0 0,clip,width=\textwidth]{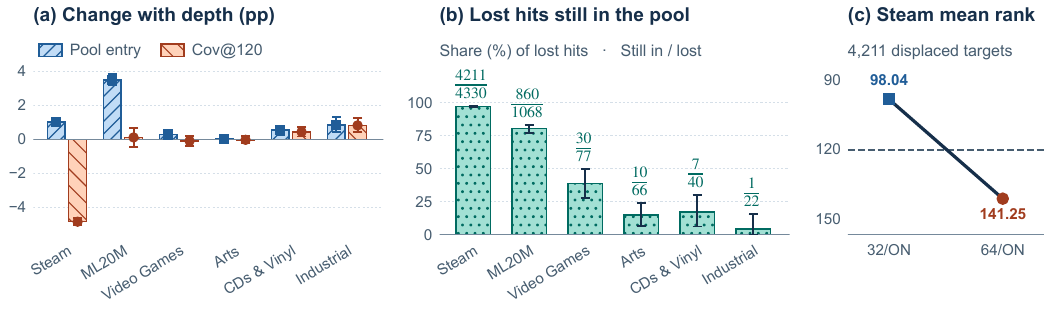}
\caption{64/\on{} versus 32/\on{} for $20+$ Cold targets with trigger and ranker fixed. (a) User averages and (b) event shares with paired user 95\% intervals. (c) Mean rank crosses 120 for the same 4,211 Steam events. Of 187,366 pairs with a higher-ranked item unique to the deeper pool, 98.90\% involve a Warm neighbor at direct ranks 33--64.}
\Description{On Steam, scoring-pool coverage rises by 1.043 points but top-120 coverage falls by 4.825. Of 4,330 lost hits, 4,211 stay in the pool and their mean rank moves from 98.04 to 141.25. On Industrial only one of 22 stays in the pool.}
\label{fig:depth}
\end{figure*}

\paragraph{Allocation and scoring.}
For the five retrospective domains we fit nonincreasing marginal coverage by stream depth on validation with isotonic regression~\cite{ayer1955empirical}. We allocate greedily, ignoring overlap, and reuse quotas offline for earlier fitting pools. Industrial and rolling windows fix $(30,45,45)$ and $W=5$ in advance.

Unless explicitly refitted, graph and prefix tests use the original scorers and Industrial's Path fit. Separate LambdaMART fits share the initial requests and tune 12 settings for Overall NDCG@10.

\paragraph{Uncertainty.}
Paired user bootstraps within domains~\cite{efron1993bootstrap} give pointwise 95\% percentile intervals (seed 2027, 10,000 draws, 4,000 for Table~\ref{tab:support} user contrasts, shared scorers and ablations). Centered two-sided tests use plus-one correction and Holm~\cite{holm1979simple} at 0.05. Families cover ten retrospective A$-$B and A$-$C0 tests, five retrospective depth contrasts, and six each for equal-count C2, reweighted gaps and request-level ranking.

We use separate Holm families for the 12 selective expansion contrasts ($\Delta_C,\Delta_W$), 12 refitting contrasts ($J,T$), 12 donor contrasts (personal advantage over C3 and its change from C2), six equal-count comparisons with popularity and five comparisons with the ranking-tuned selector. These intervals condition on predictions and donor draws, excluding variation from refitting and rebuilding histories.

\section{Where Post-Cutoff Items Are Lost}
\label{sec:results}

\subsection{RQ1. At which stage do targets disappear?}
At 32/\on{}, 81,311 of 148,869 $20+$ Cold events miss the top 120 (54.62\%). Pooling events across domains, 79,268 misses (97.49\%) receive no proposal, 388 fail admission and 1,655 rank outside the top 120 (Eq.~\eqref{eq:stops}). Within domains, 43.6--90.3\% miss and 95.73--99.14\% of misses lack a proposal (Figure~\ref{fig:miss}a--b). Perfect reranking on Industrial could recover only one of 3,068 misses.

\subsection{RQ2. How far away is a direct edge?}

Among \emph{all} misses, 76.7\% on Steam and 84.3\% on ML20M have a best direct rank beyond 64. Only 19.1\% and 6.1\% lack a direct edge from the recent anchors (Figure~\ref{fig:miss}c). In the four Amazon categories, 89.4--93.2\% lack such an edge at any depth. A different anchor or route is needed to reach these targets through the graph.

Figure~\ref{fig:motivation} conditions further on no proposal. On Steam, 2,683 such targets have a legal two-hop path. The trigger blocks 2,672 and the path cutoff excludes 11. Of the 2,780 Industrial cases with neither proposal nor direct edge, only 217 have a legal bridge. The trigger blocks 158 and the cutoff excludes 59.

\subsection{RQ3. Why can deeper search lose hits?}

At depth 64, paths add 2.15--28.47 pp of $20+$ coverage, less than at 32 throughout. Steam's gain falls from 39.757 to 28.469 pp, a drop of 11.288 pp $[11.041,11.537]$. Of 28,970 path recoveries, 64/\off{} retrieves 4,403. Of the other 24,567 in $\mathcal D$ (Eq.~\eqref{eq:distinct}), 24,258 have an edge beyond rank 64. In the three original retail domains, 62.3--75.4\% of $\mathcal D$ lack a direct edge.

\paragraph{Which targets gain?}
We group targets by best direct rank $\rho_e$, zeroing changes elsewhere and keeping the full $20+$ denominators in Eq.~\eqref{eq:macro}. Ranks 33--64 contribute positively in all six domains. Each other group (1--32, beyond 64 with an edge, and no edge) contributes negatively. Pool entry rises throughout (Figure~\ref{fig:depth}). Only Steam and CDs \& Vinyl pass Holm correction for net coverage among the five historical domains.

\begin{table}[H]
\caption{64/\on{} minus 32/\on{} for $20+$ Cold targets (pp). Rank groups sum to net Cov@120 before rounding. CI is for Net.}
\label{tab:depth}
\tabsetup\benchmarkspacing\footnotesize
\begin{tabular*}{\linewidth}{@{\extracolsep{\fill}}lcccccc@{}}
\toprule
& & \multicolumn{4}{c}{\thead{Cov@120}} & \\
\cmidrule(lr){3-6}
\thead{Domain} & \thead{Pool} & \thead{33--64} & \thead{Rest} & \thead{Net} & \thead{95\% CI} & \thead{NDCG@10} \\
\midrule
Steam & $+1.043$ & $+1.158$ & $-5.982$ & $-4.825$ & \ci{$[-5.022,-4.627]$} & $+0.120$ \\
ML20M & $+3.511$ & $+3.672$ & $-3.551$ & $+0.122$ & \ci{$[-0.446,0.679]$} & $+0.242$ \\
Video Games & $+0.293$ & $+0.893$ & $-0.975$ & $-0.082$ & \ci{$[-0.388,0.226]$} & $-0.083$ \\
Arts & $+0.027$ & $+0.476$ & $-0.493$ & $-0.017$ & \ci{$[-0.226,0.195]$} & $-0.046$ \\
CDs \& Vinyl & $+0.547$ & $+0.983$ & $-0.532$ & $+0.451$ & \ci{$[0.173,0.733]$} & $+0.179$ \\
\newdomain Industrial & $+0.865$ & $+1.275$ & $-0.446$ & $+0.829$ & \ci{$[0.427,1.270]$} & $-0.037$ \\
 
\bottomrule
\end{tabular*}
\end{table}

\begin{table*}[t]
\caption{Selective expansion at ranks 33--64. Bold marks the highest user-averaged Cov@120 on $20+$ Cold targets. Differences are in pp with pointwise 95\% intervals for coverage. The last two columns give the ranking effect of adding only Cold neighbors.}
\label{tab:expansion}
\tabsetup\benchmarkspacing\footnotesize
\begin{tabular*}{\linewidth}{@{\extracolsep{\fill}}lcccccccc@{}}
\toprule
& \multicolumn{4}{c}{\thead{$20+$ Cold Cov@120 (\%)}} & \multicolumn{2}{c}{\thead{Change in $20+$ Cold Cov@120 (pp)}} & \multicolumn{2}{c}{\thead{NDCG@10 (01$-$00)}} \\
\cmidrule(lr){2-5}\cmidrule(lr){6-7}\cmidrule(l){8-9}
\thead{Domain} & \thead{00 None} & \thead{10 Warm} & \thead{01 Cold} & \thead{11 Both} & \thead{$\Delta_C$ (01$-$00)} & \thead{$\Delta_W$ (11$-$01)} & \thead{Warm} & \thead{Overall}\\
\midrule
Steam & 57.711 & 51.668 & \best{58.948} & 52.886 & $+1.237$ \ci{$[1.159,1.317]$} & $-6.062$ \ci{$[-6.245,-5.882]$} & $-0.092$ & $+0.038$ \\
ML20M & 44.437 & 41.104 & \best{48.564} & 44.559 & $+4.127$ \ci{$[3.789,4.474]$} & $-4.006$ \ci{$[-4.447,-3.573]$} & $-0.050$ & $+0.144$ \\
Video Games & 22.948 & 22.111 & \best{23.707} & 22.866 & $+0.759$ \ci{$[0.542,0.990]$} & $-0.841$ \ci{$[-1.060,-0.635]$} & $-0.009$ & $+0.033$ \\
Arts & 8.012 & 7.712 & \best{8.405} & 7.995 & $+0.393$ \ci{$[0.224,0.572]$} & $-0.410$ \ci{$[-0.570,-0.260]$} & $-0.009$ & $-0.004$ \\
CDs \& Vinyl & 18.180 & 17.913 & \best{18.937} & 18.631 & $+0.757$ \ci{$[0.517,1.006]$} & $-0.306$ \ci{$[-0.447,-0.180]$} & $-0.008$ & $+0.086$ \\
\newdomain Industrial & 14.672 & 14.441 & \best{15.762} & 15.501 & $+1.090$ \ci{$[0.706,1.492]$} & $-0.261$ \ci{$[-0.478,-0.071]$} & $-0.008$ & $+0.001$ \\
 
\bottomrule
\end{tabular*}
\end{table*}

On Steam, deeper search adds 4.455 pp to Overall coverage but costs 4.825 pp on $20+$ Cold targets (Table~\ref{tab:depth}). With paths disabled, deeper search gains 6.463 pp on those same targets. With paths enabled, all 1,287 new hits have best direct ranks 33--64, while 4,051 of 4,330 lost hits have best ranks beyond 64.

The 3,043 net losses count events. The table weights users equally. Video Games and Arts gain 17 and 10 hits on net, yet their user averages fall slightly and both intervals span zero.

\paragraph{Who moves ahead?}
On Steam, 4,211 lost hits stay in the pool (97.25\% of losses, 95\% CI 96.75--97.73\%, or 9.55\% of 44,073 old hits). Their mean rank falls from 98.04 to 141.25 (Figure~\ref{fig:depth}c).

At depth $L$, count items ahead of each target that are shared by both pools ($c_L$) or exclusive to one ($e_L$). Of the mean 43.207 places lost, $c_{64}-c_{32}$ accounts for 1.058 and $e_{64}-e_{32}$ for 42.149.

Pair each displaced target with every higher-ranked item unique to the deeper pool. Of 187,366 pairs, 185,303 involve a Warm neighbor at direct ranks 33--64 (98.90\%, 95\% CI 98.77--99.02\%). One target can contribute many pairs.

\paragraph{A mathematical lower bound.}
Suppose we delete only Warm items unique to the deeper pool at direct ranks 33--64, preserving scores and order without backfill. For each displaced target, let $o$ count the remaining items ahead unique to that pool. Its rank would satisfy
\[
 r' = 1+c_{64}+o \le r_{32}+(c_{64}-c_{32})+o,
\]
since $r_{32}=1+c_{32}+e_{32}$. Only 47 targets have $r_{32}+c_{64}-c_{32}>120$. At most 2,063 have $o>0$ since $\sum o=187{,}366-185{,}303$. Even if these sets are disjoint, at least $4{,}211-47-2{,}063=\mathbf{2{,}101}$ lost hits would return to the top 120. Applying this deletion to the frozen order recovers 4,185 of the 4,211 targets. Across all Warm targets it costs 18,240 hits on net.

\subsection{Separating Warm and Cold expansion}

On ML20M, Cold expansion gains 4.127 pp. Adding Warm neighbors costs 4.006 pp, leaving a net gain of 0.122 pp (unrounded inputs). Across domains $\Delta_C$ ranges from $+0.393$ to $+4.127$ pp and $\Delta_W$ from $-6.062$ to $-0.261$ pp (Table~\ref{tab:expansion}). All 12 pass Holm correction (largest adjusted $p=0.0132$). Signs persist after truncating the four pools to their minimum size per request and under 7- and 28-day block resampling.

\paragraph{Revisiting the displaced hits.}
On Steam, full expansion admits more $20+$ Cold targets (45,459 to 46,663) but returns fewer (44,073 to 41,030). Cold expansion alone recovers 4,167 of the 4,211 displaced hits still in the pool and 114 of the 119 that left it, or 4,281 of 4,330 in total. Against depth 32, it gains 1,376 hits and loses 49.

\paragraph{Ranking costs.}
Warm NDCG@10 falls in all six point estimates. Only the Video Games interval includes zero. Overall intervals lie above zero on Steam, ML20M and CDs \& Vinyl and include zero elsewhere.

\begin{table*}[t]
\caption{Post hoc checks with pointwise 95\% intervals. Refitting uses $20+$ Cold Cov@120. Match gives the percentage of triggers with a C3 donor. Own minus C3 uses eligible Cold Cov@120 on jointly matched triggers. Direct and LHF share pools and a ranker (Overall per-target NDCG@10). Differences in pp.}
\label{tab:adaptation}
\tabsetup\benchmarkspacing\footnotesize
\begin{tabular*}{\linewidth}{@{\extracolsep{\fill}}lccccccc@{}}
\toprule
& \multicolumn{4}{c}{\thead{Refitting for full expansion}} & \multicolumn{2}{c}{\thead{Tighter donor matching}} & \thead{Shared ranker}\\
\cmidrule(lr){2-5}\cmidrule(lr){6-7}\cmidrule(l){8-8}
\thead{Domain} & \thead{$D_{32}$} & \thead{$D_{64}$} & \thead{$J=D_{64}-D_{32}$} & \thead{$T$ (matched depths)} & \thead{Match (\%)} & \thead{Own $-$ C3} & \thead{Direct $-$ LHF}\\
\midrule
Steam & $-11.399$ & $-9.370$ & $+2.029$ \ci{$[1.855,2.207]$} & $-10.271$ \ci{$[-10.527,-10.016]$} & 95.48 & $+3.987$ \ci{$[3.825,4.150]$} & $+0.062$ \ci{$[0.044,0.081]$} \\
ML20M & $+2.811$ & $+2.919$ & $+0.108$ \ci{$[0.042,0.186]$} & $+2.977$ \ci{$[2.625,3.344]$} & 41.18 & $+1.628$ \ci{$[0.996,2.291]$} & $+0.007$ \ci{$[-0.012,0.027]$} \\
Video Games & $+0.034$ & $+0.121$ & $+0.088$ \ci{$[-0.033,0.212]$} & $+0.197$ \ci{$[-0.097,0.492]$} & 95.37 & $+2.638$ \ci{$[2.199,3.086]$} & $+0.021$ \ci{$[-0.004,0.050]$} \\
Arts & $+0.010$ & $-0.007$ & $-0.017$ \ci{$[-0.111,0.075]$} & $-0.141$ \ci{$[-0.360,0.070]$} & 98.72 & $+0.322$ \ci{$[0.239,0.409]$} & $-0.007$ \ci{$[-0.010,-0.004]$} \\
CDs \& Vinyl & $+0.389$ & $+0.451$ & $+0.062$ \ci{$[-0.024,0.158]$} & $+0.451$ \ci{$[0.168,0.731]$} & 91.27 & $+2.634$ \ci{$[2.358,2.914]$} & $+0.045$ \ci{$[0.022,0.069]$} \\
\newdomain Industrial & $+0.829$ & $+0.900$ & $+0.071$ \ci{$[0.000,0.180]$} & $+0.865$ \ci{$[0.448,1.296]$} & 96.76 & $+0.942$ \ci{$[0.666,1.235]$} & -- \\
 
\bottomrule
\end{tabular*}
\end{table*}

\subsection{Does retraining reduce displacement?}
We cross training and test depths (32 and 64) for full expansion, retaining the depth-32 trigger and bridges. Each fit keeps its validation settings in both test pools. The depth-32 fit differs from the original in the five retrospective domains. Industrial reuses its Path fit. Let $D_L$ be the change in $20+$ Cold coverage from test depth 32 to 64 after training at depth $L$. Then $J=D_{64}-D_{32}$ measures how training changes this response. $T$ changes both depths from 32 to 64.

On Steam, deeper training narrows the loss by 2.029 pp (Table~\ref{tab:adaptation}). At test depth 64 alone, refitting gains 1.128 pp $[0.974,1.283]$. With each depth's own trainable groups, $T=-10.271$ pp. Restricting training to groups usable at both depths reverses its sign ($+0.874$ pp $[0.752,0.998]$). Under the original group rule, $J$ passes Holm correction on Steam and ML20M. Matched systems gain on ML20M, CDs \& Vinyl and Industrial after adjustment. Intervals for $T$ include zero on Video Games and Arts.

\section{RQ4. Do Personal Paths Beat Popularity?}
\label{sec:value}

\begin{table*}[t]
\caption{Eligible Cold Cov@120. Bold and underline mark the top two natural rates. Hits count events. Equal matches personal ($A_{\rm eq}$) and C2 ($C_{\rm eq}$) path counts. The CI covers $A_{\rm eq}-C_{\rm eq}$ only. Fixed uses common triggers and identical fillers. Oracle chooses once per user in hindsight. Rates weight users equally except for Item.}
\label{tab:slots}
\tabsetup\benchmarkspacing\footnotesize
\begin{tabular*}{\linewidth}{@{\extracolsep{\fill}}l*{15}{c}@{}}
\toprule
& \multicolumn{3}{c}{\thead{Natural (\%)}} & \multicolumn{2}{c}{\thead{Exclusive hits}} & \multicolumn{2}{c}{\thead{Natural (pp)}} & \multicolumn{2}{c}{\thead{Equal (\%)}} & \multicolumn{3}{c}{\thead{Equal (pp)}} & \thead{Fixed (pp)} & \thead{Item (pp)} & \thead{Oracle (pp)} \\
\cmidrule(lr){2-4}\cmidrule(lr){5-6}\cmidrule(lr){7-8}\cmidrule(lr){9-10}\cmidrule(lr){11-13}\cmidrule(lr){14-14}\cmidrule(lr){15-15}\cmidrule(l){16-16}
\thead{Domain} & \thead{A} & \thead{B} & \thead{C0} & \thead{A only} & \thead{B only} & \thead{A$-$B} & \thead{A$-$C0} & \thead{$A_{\rm eq}$} & \thead{$C_{\rm eq}$} & \thead{$A_{\rm eq}{-}\mathrm B$} & \thead{$A_{\rm eq}{-}C_{\rm eq}$} & \thead{95\% CI} & \thead{A$-$C2} & \thead{A$-$B} & \thead{Gain vs.\ B} \\
\midrule
Steam & \second{56.692} & \best{62.825} & 53.814 & 3,434 & 8,213 & $-6.134$ & $+2.878$ & 57.632 & 55.085 & $-5.194$ & $+2.546$ & \ci{$[2.422,2.670]$} & $+3.800$ & $+0.217$ & $+4.288$ \\
ML20M & 41.355 & \best{47.237} & \second{42.625} & 670 & 2,086 & $-5.882$ & $-1.270$ & 42.716 & 42.066 & $-4.521$ & $+0.650$ & \ci{$[0.439,0.867]$} & $+1.185$ & $-0.050$ & $+1.161$ \\
Video Games & \second{12.501} & \best{18.890} & 10.587 & 402 & 1,221 & $-6.389$ & $+1.914$ & 12.797 & 10.667 & $-6.093$ & $+2.130$ & \ci{$[1.775,2.482]$} & $+2.638$ & $-0.374$ & $+2.808$ \\
Arts & \second{3.324} & \best{3.416} & 3.065 & 89 & 109 & $-0.093$ & $+0.259$ & 3.332 & 3.074 & $-0.085$ & $+0.258$ & \ci{$[0.193,0.326]$} & $+0.323$ & $+0.038$ & $+0.310$ \\
CDs \& Vinyl & \second{7.712} & \best{16.312} & 6.293 & 494 & 2,586 & $-8.599$ & $+1.419$ & 8.764 & 6.602 & $-7.547$ & $+2.162$ & \ci{$[1.947,2.390]$} & $+2.509$ & $-0.364$ & $+1.854$ \\
\newdomain Industrial & \second{5.548} & \best{7.441} & 4.759 & 124 & 320 & $-1.892$ & $+0.789$ & 5.772 & 5.007 & $-1.668$ & $+0.765$ & \ci{$[0.535,1.002]$} & $+0.907$ & $-0.083$ & $+1.123$ \\
 
\bottomrule
\end{tabular*}
\end{table*}

\begin{figure*}[t]
\centering
\includegraphics[trim=0 10bp 0 1bp,clip,width=.94\textwidth]{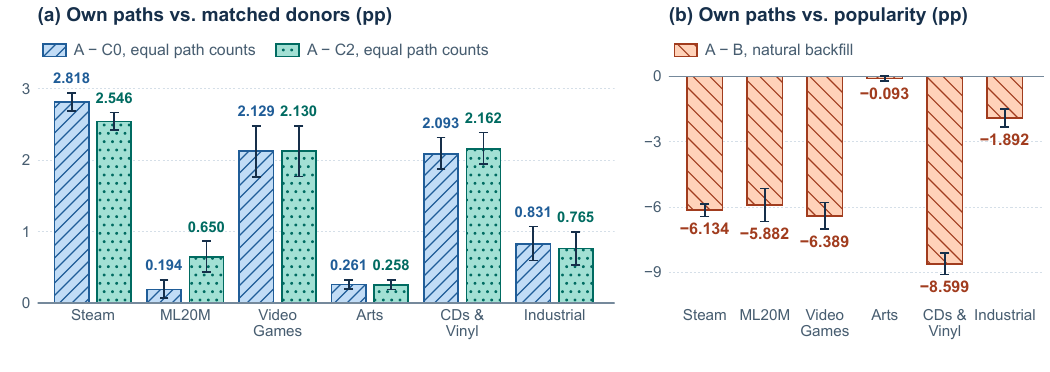}
\caption{Eligible Cold coverage by user with paired 95\% intervals. (a) Equal path counts. (b) Natural backfill. Only Industrial in (b) was prespecified.}
\Description{Personal paths lead both equal-count donor controls across six domains. Popularity leads the original path policy in all six by point estimate.}
\label{fig:assignment}
\end{figure*}

\begin{table*}[t]
\caption{Coverage@120 differences (pp). User averages in the first three blocks. Intervals cover high minus low A$-$B and refitted Path minus Pop on $20+$ targets. For event contrasts $D$, the interval and mass per group refer to reweighting.}
\label{tab:support}
\tabsetup\benchmarkspacing\footnotesize
\begin{tabular*}{\linewidth}{@{\extracolsep{\fill}}lcccccccccccc@{}}
\toprule
& \multicolumn{2}{c}{\thead{\on{} $-$ \off{}}} & \multicolumn{3}{c}{\thead{Fixed slots (A$-$B)}} & \multicolumn{2}{c}{\thead{Refit (Path $-$ Pop)}} & \multicolumn{5}{c}{\thead{Event contrast $D$ (A$-$B)}} \\
\cmidrule(lr){2-3}\cmidrule(lr){4-6}\cmidrule(lr){7-8}\cmidrule(l){9-13}
\thead{Domain} & \thead{1--19} & \thead{$20+$} & \thead{1--19} & \thead{$20+$} & \thead{95\% CI} & \thead{$20+$} & \thead{95\% CI} & \thead{All} & \thead{Shared} & \thead{Rewtd.} & \thead{95\% CI} & \thead{Mass} \\
\midrule
Steam & $-0.652$ & $+39.757$ & $+0.145$ & $-6.487$ & \ci{$[-6.949,-6.314]$} & $-6.984$ & \ci{$[-7.293,-6.689]$} & $-6.329$ & $+1.064$ & $+0.511$ & \ci{$[-0.215,1.189]$} & 982 \\
ML20M & $-0.179$ & $+12.615$ & $-0.119$ & $-6.586$ & \ci{$[-7.295,-5.647]$} & $-6.909$ & \ci{$[-7.719,-6.121]$} & $-3.176$ & $+1.737$ & $-0.251$ & \ci{$[-0.441,-0.071]$} & 3,997 \\
Video Games & $-0.329$ & $+16.074$ & $+0.293$ & $-11.533$ & \ci{$[-12.957,-10.747]$} & $-12.331$ & \ci{$[-13.422,-11.234]$} & $-10.539$ & $+3.135$ & $+2.060$ & \ci{$[1.238,2.879]$} & 2,355 \\
Arts & $+0.188$ & $+2.630$ & $+0.096$ & $-0.564$ & \ci{$[-1.005,-0.323]$} & $-3.102$ & \ci{$[-3.753,-2.454]$} & $-0.512$ & $+0.658$ & $+0.434$ & \ci{$[0.251,0.633]$} & 5,212 \\
CDs \& Vinyl & $+0.963$ & $+10.257$ & $-4.327$ & $-17.308$ & \ci{$[-14.178,-11.745]$} & $-18.182$ & \ci{$[-19.437,-16.933]$} & $-11.778$ & $-4.864$ & $+1.700$ & \ci{$[0.803,2.746]$} & 5,023 \\
\newdomain Industrial & $+0.355$ & $+5.829$ & $+0.248$ & $-7.089$ & \ci{$[-8.642,-6.044]$} & $-7.764$ & \ci{$[-9.148,-6.327]$} & $-6.059$ & $+1.354$ & $+1.073$ & \ci{$[0.292,1.850]$} & 1,928 \\
 
\bottomrule
\end{tabular*}
\end{table*}

\begin{table*}[t]
\caption{Path minus Pop (pp), at most 240 scored and 120 returned. Bold marks higher NDCG@10 (\%). Warm and Cold contributions sum to the refitted per-target gap before rounding.}
\label{tab:ranking}
\tabsetup\benchmarkspacing\footnotesize
\begin{tabular*}{\linewidth}{@{\extracolsep{\fill}}lcccccccccccc@{}}
\toprule
& \multicolumn{3}{c}{\thead{Shared ranker}} & \multicolumn{9}{c}{\thead{Separate fits}}\\
\cmidrule(lr){2-4}\cmidrule(l){5-13}
& \multicolumn{3}{c}{\thead{Overall per target}} & \multicolumn{4}{c}{\thead{Overall per target}} & \thead{Cold} & \multicolumn{2}{c}{\thead{Contributions}} & \multicolumn{2}{c}{\thead{Overall per request}}\\
\cmidrule(lr){2-4}\cmidrule(lr){5-8}\cmidrule(lr){9-9}\cmidrule(lr){10-11}\cmidrule(l){12-13}
\thead{Domain} & \thead{Path} & \thead{Pop} & \thead{$\Delta$} & \thead{Path} & \thead{Pop} & \thead{$\Delta$} & \thead{95\% CI} & \thead{$\Delta$ Cov@120} & \thead{Warm} & \thead{Cold} & \thead{$\Delta$} & \thead{95\% CI} \\
\midrule
Steam & \best{6.199} & 5.664 & $+0.535$ & \best{6.128} & 5.522 & $+0.605$ & \ci{$[0.552,0.658]$} & $-6.321$ & $+0.984$ & $-0.379$ & $+0.615$ & \ci{$[0.561,0.667]$} \\
ML20M & 5.454 & \best{5.758} & $-0.304$ & 5.426 & \best{5.774} & $-0.348$ & \ci{$[-0.554,-0.151]$} & $-5.972$ & $+0.315$ & $-0.663$ & $-0.415$ & \ci{$[-0.721,-0.118]$} \\
Video Games & 2.251 & \best{2.532} & $-0.281$ & 2.259 & \best{2.550} & $-0.291$ & \ci{$[-0.399,-0.184]$} & $-6.517$ & $+0.059$ & $-0.350$ & $-0.287$ & \ci{$[-0.396,-0.179]$} \\
Arts & \best{0.726} & 0.593 & $+0.133$ & \best{0.727} & 0.723 & $+0.004$ & \ci{$[-0.013,0.021]$} & $-0.467$ & $+0.003$ & $+0.001$ & $+0.004$ & \ci{$[-0.013,0.022]$} \\
CDs \& Vinyl & 1.661 & \best{2.179} & $-0.518$ & 1.649 & \best{2.342} & $-0.692$ & \ci{$[-0.781,-0.606]$} & $-7.405$ & $+0.030$ & $-0.723$ & $-0.702$ & \ci{$[-0.791,-0.615]$} \\
\newdomain Industrial & \best{0.767} & 0.748 & $+0.019$ & 0.767 & \best{0.780} & $-0.013$ & \ci{$[-0.043,0.017]$} & $-1.425$ & $+0.012$ & $-0.025$ & $-0.015$ & \ci{$[-0.046,0.016]$} \\
 
\bottomrule
\end{tabular*}
\end{table*}

\subsection{Popularity wins the prespecified test}

We now include all eligible Cold targets. On Industrial, natural A covers 5.548\% and B covers 7.441\% by user, giving A$-$B of $-1.8921$ pp $[-2.3071,-1.4813]$ (Table~\ref{tab:slots}). Of 8,438 users, 118 gain, 313 lose and 8,007 tie. Triggers cover 80.37\% of requests and 53.52\% of eligible events. A gains 124 hits and loses 320 among 16,606 events ($-1.180$ pp by event).

B also leads in all five retrospective domains by point estimate. Only Arts A$-$B ($-0.093$ pp $[-0.199,0.012]$, adjusted $p=0.083$) misses the Holm threshold among ten tests.

\paragraph{Whose coverage improves?}
Weighting items equally gives $-0.083$ pp $[-0.236,0.069]$ on Industrial. Steam changes sign to $+0.217$ pp $[-0.165,0.600]$ and Arts to $+0.038$ pp $[0.012,0.066]$. These intervals resample items, ignoring dependence through shared users and graph states.

\paragraph{How much could a user-level choice gain?}
For user $u$ let $\delta_u$ denote A$-$B in pp and $g(u)$ indicate choosing A over B. The gain over B satisfies
\begin{equation}
 \frac{1}{|U_G|}\sum_{u\in U_G}g(u)\delta_u
 \le \frac{1}{|U_G|}\sum_{u\in U_G}\max(0,\delta_u).
 \label{eq:oracle}
\end{equation}
Choosing A when $\delta_u>0$ gains 1.123 pp on Industrial and 4.288 pp on Steam using test labels (Table~\ref{tab:slots}). For mixing to beat the better tail on a given request, both tails need exclusive hits. Only 286 of 202,367 requests with eligible targets qualify.

\subsection{Path assignment and popularity backfill}

On ML20M, popularity fills 19.79\% of C0 slots versus 10.09\% for A. Equalizing path counts turns a 1.270 pp donor lead into a 0.194 pp personal lead. Under C2, $A_{\rm eq}$ beats $C_{\rm eq}$ by 0.258--2.546 pp across six domains (Figure~\ref{fig:assignment}a, all adjusted $p=0.0006$).

Comparing the same personal lists with B gives $\mathrm B>A_{\rm eq}>C_{\rm eq}$ by point estimate in all six domains (Table~\ref{tab:slots}). Across all eligible targets $A_{\rm eq}$ trails B by 0.085--7.547 pp. On Industrial this post hoc gap is $-1.668$ pp. B leads after six-way Holm correction in five domains. The Arts interval includes zero.

Equal path counts can leave different popular items available. With identical fillers on commonly matched triggers, personal paths still lead C2 in all six domains (Table~\ref{tab:slots}). Intervals condition on sampled donors. Absolute standardized differences in inactivity remain 0.160--0.531 under C2.
\paragraph{Tighter donor matching.}
For history length and days since last activity, C3 further requires each difference in $\log(1+x)$ to lie within 0.2 validation standard deviations. We compare personal, C2 and C3 paths on jointly matched triggers at a common path count with identical popularity fillers per draw. Personal paths beat C3 by 0.322--3.987 pp in all six domains after correction (Table~\ref{tab:adaptation}). Changes from the C2 advantage have intervals spanning zero. ML20M retains only 5,245 of 12,738 triggers, with a standardized difference of 0.214 in active days over the past month.

\subsection{Which alternative does a path replace?}

On $20+$ Cold targets, paths beat \off{} but trail popularity at fixed slots and after refitting in all six domains (Table~\ref{tab:support}). Industrial's differences are $+5.829$, $-7.089$ and $-7.764$ pp.

\paragraph{How much does the mix of targets matter?}
The user-averaged A$-$B gap is more negative for $20+$ targets throughout. To examine composition, compute $D=(A-B)_{20+}-(A-B)_{1\text{--}19}$ by event. Bin age in days, 30-day count and history length at lower bounds $(1,8,31,91,366)$, $(0,1,5,20,100)$ and $(1,5,20,50,100)$. Restrict each group to cells containing both. Then average within-cell gaps using the smaller count per cell, rebuilding cells and weights in every paired user resample.

All six raw contrasts are negative. Five turn positive after restriction and weighting. Four are significantly positive after Holm correction. ML20M remains negative. On Steam, restricting to shared cells reverses the sign. Weighting then lowers $D$ to $+0.511$ pp and its interval spans zero. Mass per group is just 1.26\% of the high-group count. A recent count of 20 precludes low support. We cannot infer a decision threshold at 20 from this comparison.

\paragraph{Which events account for the deficit?}
Rank visible vectorized Cold items daily by cumulative count, ties by ID. Keeping Eq.~\eqref{eq:macro}'s denominators, the top 1\% contribute $-2.004$ pp and the rest $+0.112$ pp $[-0.045,0.266]$ on Industrial. On Steam these contributions are $+1.357$ and $-7.491$ pp.

\subsection{Popularity at the same candidate budget}

After separate fits, only Steam shows a clear Path lead in Overall NDCG@10 (Table~\ref{tab:ranking}). Pop leads on ML20M, Video Games and CDs \& Vinyl with either ranker. On Arts the Path advantage shrinks from 0.133 pp $[0.113,0.152]$ to 0.004 pp $[-0.013,0.021]$. Pop leads Cold coverage throughout after refitting.

\paragraph{What drives Steam's ranking gain?}
We sum Warm and Cold discounted gains separately while retaining each user's full denominator in Eq.~\eqref{eq:macro}. Warm contributes $+0.984$ pp and Cold $-0.379$ pp, yielding $+0.605$ pp. On ML20M the Warm gain falls short of the Cold loss. The $20+$ Cold contribution is negative in every domain.

\paragraph{Multiple positives.}
We divide each request's top-ten gain by its ideal gain over all positives, then average requests within users and users equally. All six Overall signs persist. All except Arts and Industrial pass Holm correction. On ML20M the difference is $-0.415$ pp overall but $-0.113$ pp $[-0.401,0.179]$ on multi-positive requests alone.

\paragraph{Selection and repeats.}
Validation and test favor the same source in four domains (Tables~\ref{tab:fits} and~\ref{tab:ranking}). Steam switches from a 0.240 pp popularity lead to a 0.605 pp path lead.
Eight CUDA fits at seed 42 preserve the CPU signs for Overall NDCG@10 and Cold coverage in the five historical domains. Intervals exclude refitting variance.

\section{Additional Comparisons and Robustness}
\label{sec:robust}

\begin{table*}[t]
\caption{CT-SSR ablations on per-target Overall NDCG@10 (\%). $\Delta$ is full minus variant in pp with paired 95\% intervals. Bold and underline mark the top two estimates per row. Dashes indicate untested variants.}
\label{tab:ablations}
\tabsetup\benchmarkspacing\footnotesize
\begin{tabular*}{\linewidth}{@{\extracolsep{\fill}}lcccccccccc@{}}
\toprule
& & \multicolumn{3}{c}{\thead{No second hop (\off{})}} & \multicolumn{3}{c}{\thead{No Warm/Cold split (retuned)}} & \multicolumn{3}{c}{\thead{Core scorer only (retuned)}}\\
\cmidrule(lr){3-5}\cmidrule(lr){6-8}\cmidrule(l){9-11}
\thead{Domain} & \thead{Full} & \thead{Score} & \thead{$\Delta$} & \thead{95\% CI} & \thead{Score} & \thead{$\Delta$} & \thead{95\% CI} & \thead{Score} & \thead{$\Delta$} & \thead{95\% CI}\\
\midrule
Steam & \second{6.199} & 5.652 & $+0.548$ & \ci{$[0.488,0.608]$} & 4.944 & $+1.255$ & \ci{$[1.179,1.336]$} & \best{6.210} & $-0.011$ & \ci{$[-0.016,-0.006]$} \\
ML20M & \best{5.454} & 5.332 & $+0.122$ & \ci{$[0.053,0.198]$} & 5.376 & $+0.079$ & \ci{$[-0.035,0.196]$} & \second{5.441} & $+0.013$ & \ci{$[-0.085,0.102]$} \\
Video Games & \best{2.251} & 1.701 & $+0.549$ & \ci{$[0.450,0.654]$} & 1.814 & $+0.437$ & \ci{$[0.323,0.557]$} & \second{2.246} & $+0.005$ & \ci{$[-0.033,0.040]$} \\
Arts & \second{0.726} & 0.724 & $+0.002$ & \ci{$[-0.007,0.011]$} & \best{0.774} & $-0.049$ & \ci{$[-0.074,-0.025]$} & 0.718 & $+0.007$ & \ci{$[-0.003,0.017]$} \\
CDs \& Vinyl & \best{1.661} & 1.218 & $+0.444$ & \ci{$[0.379,0.513]$} & 1.280 & $+0.381$ & \ci{$[0.312,0.450]$} & \second{1.658} & $+0.003$ & \ci{$[-0.013,0.018]$} \\
\newdomain Industrial & \second{0.767} & \best{0.792} & $-0.026$ & \ci{$[-0.044,-0.008]$} & --- & --- & --- & --- & --- & --- \\
 
\bottomrule
\end{tabular*}
\end{table*}

\paragraph{What the benchmarks establish.}
In Table~\ref{tab:benchmarks}, Path leads on Steam and Arts, Pop in the other three domains. Catalog access varies across methods. Our learned hybrid fusion (LHF) adaptation~\cite{dong2026lhf} selects from the Path pool, tuning for coverage. Path leads LHF by 0.003--0.045 pp in NDCG@10. With a common 11-feature scorer, only Steam ($+0.0451$ pp) and CDs \& Vinyl ($+0.0246$ pp) have intervals above zero. Intervals span zero on ML20M, Video Games and Arts, where the gap becomes $-0.0036$ pp $[-0.0072,0.0001]$.

We also select LHF by validation Overall NDCG@10 after reranking with the same 11-feature model. On identical depth-32 pools, direct scoring leads this adaptation on Steam and CDs \& Vinyl and trails it on Arts after five-way Holm correction (Table~\ref{tab:adaptation}). The ML20M and Video Games intervals include zero. This comparison covers only the restricted selector and these five domains.

\paragraph{Component effects.}
At fixed settings, two hops improve Overall NDCG@10 in all five historical domains, with four intervals excluding zero (Table~\ref{tab:ablations}). Industrial gains 0.275 pp in coverage but loses 0.026 pp in NDCG@10. The unsplit model leads on Arts.

\paragraph{Capacity and allocation.}
With a fixed 11-feature ranker, pool expansion adds 0.164--1.565 pp in Overall coverage. Splitting alone changes it by less than 0.017 pp. Paths beat expansion in four domains and trail popularity in all five (Table~\ref{tab:steps}).

On Steam, $20+$ requests average 220.78 candidates at 32/\on{} and 238.12 at 64/\on{}. On 1,240 timed requests, mean edge reads rise from 300 to 398 and p95 pool construction time from 0.322 to 0.415 ms (one CPU thread, median of three, cached semantics, excluding ranking).

\paragraph{Budgets and time.}
With scaled quotas and triggers, fixed scorers and a $2K$ cap, popularity beats paths and paths beat \off{} on Cold coverage at $K=50,120,200$ on Steam, ML20M and Arts. With windows at percentiles $(60,65,70,80)$ and $(70,75,80,90)$ and three seeds sharing users, paths beat \off{} by 1.13--34.76 pp and trail popularity by 1.41--8.24 pp on eligible Cold coverage.

\paragraph{Dependence across users and days.}
Industrial A$-$B is $-2.066$ pp after excluding 1,600 users shared with earlier Amazon tests. Excluding anyone with positives in earlier domains leaves 1,665 users and gives $-2.042$ pp. Reweighting predictions in 7- and 28-day blocks with fixed histories gives full-sample intervals $[-2.121,-1.490]$ and $[-2.237,-1.390]$.

\paragraph{Switching sources.}
With a shared ranker, switching by Overall NDCG@10 (validation-tuned window of 7, 30 or 90 days, margin and fallback) trails the best hindsight mixture in four domains and ties on Arts. It trails paths on Steam by 0.027 pp and popularity on CDs \& Vinyl by 0.079 pp.

For fixed slots we hold out Steam, ML20M or all Amazon domains. Ridge regression on other sources' validation triggers (penalty 0.01, equal domain weights) predicts A$-$B from $d/k_C$, the fraction of endpoints with multiple bridges and B's share of eligible 30-day counts. It always selects B. The maximum prediction over the feature ranges stays nonpositive in 99.65--100\% of 10,000 validation user resamples.

\paragraph{How much can mixing add?}
Replace B-only items from the end with A-only items in path order. Choosing the swap count per request with test labels beats the better whole tail on just 167 requests (179 extra hits). This hindsight gain is 0.446 pp on ML20M and at most 0.032 pp elsewhere.

\paragraph{Replaying the graph.}
All 766,657 target graph labels match the first replay. The old cache retained 140,043 of 532,291 lists. All match despite a change in the admission script's checksum. Regenerating semantic lists changes 92 top-120 sets but leaves target coverage and top-ten gain unchanged under eight fixed policies.

\section{Related Work}
\label{sec:related}

\paragraph{Item cold start over time.}
Before feedback arrives, retrievers can use content~\cite{schein2002coldstart,volkovs2017dropoutnet,wei2021clcrec}. UniSRec transfers text features~\cite{hou2022unisrec} and Pembek et al.~\cite{pembek2025letitgo} constrain drift from content initialization. IDEA simulates distribution shifts~\cite{liao2025idea} and PAM uses streaming feedback~\cite{luo2025pam}. Per-user splits risk revealing future items~\cite{ji2023critical,sun2023fresh}. We fix the training vocabulary and update evidence daily.

\paragraph{Where retrieval fails.}
Hron et al.~\cite{hron2021interactions} study how candidate generators interact with rankers. Dong et al.~\cite{dong2026lhf} and Wang~\cite{wang2026ceiling} show how retrieval limits reranking. FPMC models transitions~\cite{rendle2010fpmc}, LightGCN propagates along edges~\cite{he2020lightgcn} and CGRC infers edges from content~\cite{kim2024cgrc}. We follow intermediates as in graph walks~\cite{paudel2017rp3beta} and track each target from its untruncated neighborhood to its final rank as depth changes.

\paragraph{Which source deserves a slot?}
Time-aligned popularity strengthens a simple baseline~\cite{ji2020revisit}. Huang et al.~\cite{huang2025fusion} optimize channel weights and RoutePO~\cite{zheng2026routepo} learns user-specific mixtures. Our fixed prefix preserves every Warm rank while testing which Cold hits a path gains or loses against popularity.

\section{Discussion and Conclusion}

Feedback can accumulate without creating an edge from a user's recent history. When an edge exists, its rank limits access. Even a wider search can displace old hits as Warm and Cold items compete for 120 slots. On Steam the share of $20+$ misses without a proposal falls from 95.73\% to 84.13\% as depth doubles, yet final coverage falls too. Admitting only the additional Cold neighbors raises coverage for well-supported Cold targets across all six domains. Admitting Warm neighbors too erodes that gain. The cost of selective expansion appears elsewhere in the ranking, with lower Warm NDCG@10 point estimates throughout.

Personal paths beat matched donor paths in all six domains. At the same slot budget, recent popularity has the highest user-averaged coverage point estimates. The value of a path depends on the alternative it replaces.

\paragraph{Limitations.}
Selective expansion uses the original trigger and ranker. We refit only for joint expansion, and the Steam result depends on the training groups. We study known users at daily resolution. Text and pretraining may encode later information. Exposure may shape edges and donor differences. Only the Industrial coverage test was locally prespecified. Logs cannot establish long-run effects.

\section*{Generative AI Disclosure}
OpenAI Codex assisted with experiment planning, manuscript drafting and revision, reference lookup, LaTeX preparation, figure and table generation, and scripts for checking reported results against aggregate tables and per-user counts.

\appendix
\section{Reproducing the Comparisons}
\label{sec:appendix}

\subsection{Training configuration}
Both sources sample the same user prefixes by user hash (up to 45,000 requests). LambdaMART~\cite{burges2010lambdamart} retains groups containing both labels. We fit the 11 features on the core and all 15 on the expanded pool using deterministic CPU LightGBM 4.6.0~\cite{ke2017lightgbm}, seed 42, learning rate 0.05, 100 trees, depth four and seven leaves. We cross four options (core pool only, then $m=1.5,0.5,0$) with $w=0,0.5,1$ in order, taking the first maximum of validation Overall NDCG@10.

For graph and prefix tests the original $(m,w)$ are $(0,0)$ on Steam, $(0.5,0.5)$ on Arts and $(0,0.5)$ on the other retrospective domains. Industrial uses the Path fit in Table~\ref{tab:fits}.

\begin{table}[H]
\caption{Training requests, joint groups and settings. Val.\ gives Path minus Pop in validation Overall NDCG@10 (pp).}
\label{tab:fits}
\tabsetup\footnotesize
\begin{tabular*}{\linewidth}{@{\extracolsep{\fill}}lcccccc@{}}
\toprule
& & \multicolumn{2}{c}{\thead{Groups}} & \multicolumn{2}{c}{\thead{$(m,w)$}} & \\
\cmidrule(lr){3-4}\cmidrule(l){5-6}
\thead{Domain} & \thead{Req.} & \thead{Path} & \thead{Pop} & \thead{Path} & \thead{Pop} & \thead{Val.} \\
\midrule
Steam & 45,000 & 15,392 & 15,479 & $(0,0.5)$ & $(0,1)$ & $-0.240$ \\
ML20M & 36,550 & 16,506 & 17,164 & $(1.5,0.5)$ & $(0,0.5)$ & $-0.085$ \\
Video Games & 17,104 & 2,353 & 2,526 & $(0,0.5)$ & $(0,0.5)$ & $-0.386$ \\
Arts & 44,973 & 2,439 & 2,506 & $(0,1)$ & $(0,0)$ & $+0.009$ \\
CDs \& Vinyl & 45,000 & 3,665 & 4,265 & $(0,1)$ & $(0,1)$ & $-0.249$ \\
\newdomain Industrial & 27,233 & 1,519 & 1,517 & $(0,0)$ & $(0.5,0.5)$ & $+0.014$ \\
 
\bottomrule
\end{tabular*}
\end{table}

\paragraph{Depth-specific fits.}
We rebuild training pools at 32 and 64 and apply the same within-group label rule separately at each depth. The sensitivity check uses groups trainable at both depths. A repeat run reproduced all 36 new models and 3,291 non-timing shards byte for byte. Independent ranking checks on eight H20 GPUs agreed on 23,779,349 target ranks. These checks hold the sample fixed.

\subsection{Competing methods}
\paragraph{Retrieval controls.}
Direct-Mix joins semantic and unsplit direct retrieval. Masking extra items with a fixed scorer isolates expansion. Unstratified paths pool Warm and Cold neighbors. The core scorer tunes $m$ with $w=0$. Popularity replaces paths before scoring and retains available graph features. Our restricted LHF adaptation~\cite{dong2026lhf} learns a binary selector on \on{} pools containing a positive. It uses stream scores, ranks and overlap, history length, frequency, Cold status, and text length. We tune depth $\{3,5\}$, leaves $\{7,15\}$, and rounds $\{50,100\}$. The base scorer reorders up to 120 selected items. We select by validation coverage in the original comparison and by validation NDCG@10 after reranking in Table~\ref{tab:adaptation}.

\paragraph{Earlier five-domain adaptations.}
Archived runs use seed 42 and exclude Industrial. Three models restrict IDs to the Warm vocabulary and score Cold targets as misses. SASRec~\cite{kang2018sasrec} uses two 128-dimensional layers, one head, and sequences of length 50. IDEA-SASRec~\cite{liao2025idea} adds invariance across environments. Both use a learning rate of 0.001 on Steam and 0.0003 elsewhere, except for SASRec on CDs \& Vinyl (0.001). RIDRec~\cite{xia2026ridrec} trains at 0.001 with three 128-dimensional encoders for shared, semantic, and collaborative roles.

UniSRec~\cite{hou2022unisrec} trains an eight-expert adapter per domain on frozen BGE vectors. CGRC~\cite{kim2024cgrc} masks 30\% of Warm edges in a two-layer LightGCN and reconstructs 20 edges per arriving Cold item. The \emph{Let It Go} adaptation~\cite{pembek2025letitgo} uses 64 principal components and residual radius 0.5. Our PAM adaptation~\cite{luo2025pam} projects BGE vectors to eight dimensions and runs up to eight six-task batches per day. We reverse the original task to rank items per user.

\subsection{Retrieval and slot assignment}
\begin{algorithm}[H]
\caption{Daily retrieval and the separate slot comparison}
\label{alg:replay}
\small
\begin{algorithmic}[1]
\Require Daily snapshots, quotas, width $W$, fitted scorers
\For{each UTC day $t$ in chronological order}
  \State Read the catalog, histories, counts and graph through $t-1$.
  \For{each request $(u,t)$}
    \State Retrieve unseen $S,D_W,D_C$ (direct depth 32).
    \State Remove the first $k_S$ items of $S$ from $D_C$.
    \State $d\gets |D_C|$, $q\gets 0$, $P\gets[\,]$
    \If{$d<\min(15,k_C)$}
      \State $q\gets k_C-d$. Take up to $W$ bridges per anchor.
      \State Score Cold neighbors of bridges by Eq.~\eqref{eq:path}.
      \State $P\gets$ unique unseen Cold endpoints by score.
    \EndIf
    \For{$j\in\{\off,\on\}$}
      \State $C_j\gets D_C$. For \on{}, append distinct new items in $P$.
      \State Fill core from $(S,D_W,C_j)$ by quota, then backfill.
      \State Extend by up to $K$ items, cycling through top-$K$ lists.
      \State Normalize both scorers on the core.
      \State $R_j\gets$ first $K$ by Eq.~\eqref{eq:score}, ties by smaller ID.
    \EndFor
    \State Copy the first $K-q$ entries of $R_{\off}$ for A, B and C0.
    \State Fill $q$ Cold slots without reranking (Section~\ref{sec:slots}).
  \EndFor
  \State Update the snapshot with day $t$ feedback.
\EndFor
\end{algorithmic}
\end{algorithm}

In one Industrial request ($d=14$), paths take core slots 61--91 and semantic ranks 31--59 fill slots 92--120. The pool reaches 198 items.

All 19,756,256 slots on 455,500 triggers were filled (Table~\ref{tab:fill}). We checked prefix, length, Cold count and Warm ranks and IDs across 17 lists per request. On 10,177 Steam triggers, deduplication leaves fewer than two history records. C0 defaults to B. Fixing only Cold/Warm labels changed 311 Warm ranks on ML20M. The shared prefix changed none.

\begin{table}[H]
\caption{Triggers, slots and popularity fill rates for A and C0.}
\label{tab:fill}
\tabsetup\footnotesize
\begin{tabular*}{\linewidth}{@{\extracolsep{\fill}}lcccc@{}}
\toprule
\thead{Domain} & \thead{$q>0$ (\%)} & \thead{Slots} & \thead{A (\%)} & \thead{C0 (\%)}\\
\midrule
Steam & 88.54 & 12,388,675 & 4.85 & 10.12 \\
ML20M & 30.09 & 535,318 & 10.09 & 19.79 \\
Video Games & 75.58 & 1,168,460 & 2.24 & 3.46 \\
Arts & 74.55 & 503,204 & 1.85 & 2.03 \\
CDs \& Vinyl & 77.72 & 3,683,505 & 15.63 & 9.51 \\
\newdomain Industrial & 80.37 & 1,477,094 & 7.45 & 7.98 \\
 
\bottomrule
\end{tabular*}
\end{table}

\begin{table}[H]
\caption{Overall coverage changes (pp), fixed 11-feature scorer. The last two columns compare Hop to Pop and LHF.}
\label{tab:steps}
\tabsetup\footnotesize
\begin{tabular*}{\linewidth}{@{\extracolsep{\fill}}lccccc@{}}
\toprule
\thead{Domain} & \thead{Expand} & \thead{Split} & \thead{Hop} & \thead{vs.\ Pop} & \thead{vs.\ LHF} \\
\midrule
Steam & $+0.881$ & $+0.0002$ & $+9.928$ & $-1.857$ & $+0.590$ \\
ML20M & $+1.565$ & $+0.0101$ & $+3.511$ & $-2.449$ & $+0.627$ \\
Video Games & $+0.680$ & $+0.0070$ & $+4.059$ & $-3.481$ & $+0.430$ \\
Arts & $+0.507$ & $-0.0007$ & $+0.177$ & $-0.075$ & $+0.033$ \\
CDs \& Vinyl & $+0.164$ & $+0.0163$ & $+1.340$ & $-3.791$ & $+0.133$ \\
 
\bottomrule
\end{tabular*}
\end{table}

\bibliographystyle{ACM-Reference-Format}
\interlinepenalty=10000 
\balance
\bibliography{references}
\end{document}